%% file: _DAC27_.tex
\documentclass[conference,9pt]{IEEEtran}
\input{docs/0_package.tex}

\def\BibTeX{{
    \rm B\kern-.05em{\sc i\kern-.025em b}\kern-.08em
    T\kern-.1667em\lower.7ex\hbox{E}\kern-.125emX
}}

\input{macro}

\begin{document}

\title{\SysPartTitle}
\input{docs/0_authors.tex}
\IEEEaftertitletext{\vspace{-10\baselineskip}}

\maketitle

\input{docs/1_abstract}

\input{docs/2_introduction}

\input{docs/3_formulation}

\input{docs/4_benchmark}

\input{docs/5_algorithm}

\input{docs/6_experiment}

\input{docs/7_conclusion}

\input{docs/8_acknowledge}

\balance
\begingroup
\footnotesize
\bibliographystyle{IEEEtran}
\bibliography{references/TOP.bib, references/ref.bib}
\endgroup

\end{document}

%% file: docs/0_package.tex
\usepackage{amsmath,amsfonts}
\usepackage{amssymb}
\usepackage{amsthm}
\usepackage{mathtools} 
\usepackage{bm}

\usepackage{array}
\usepackage{tabularx}
\usepackage{makecell}
\usepackage{multirow}
\usepackage{booktabs}
\usepackage{arydshln}
\usepackage{threeparttable}
\usepackage{float}
\usepackage{colortbl}
\usepackage{hhline}

\usepackage{graphicx}
\usepackage[caption=false,font=normalsize,labelfont=sf,textfont=sf]{subfig}

\usepackage{algorithm}
\usepackage[noend]{algpseudocode}

\usepackage[numbers,sort&compress]{natbib}
\usepackage[colorlinks=true,linkcolor=blue,citecolor=blue,urlcolor=blue]{hyperref}

\usepackage{verbatim}
\usepackage{textcomp}
\usepackage{xcolor}      
\usepackage{enumerate}
\usepackage{pifont}
\usepackage{url}
\usepackage{xspace}

\usepackage{siunitx}     
\usepackage{etoolbox}    

\theoremstyle{definition}
\newtheorem{definition}{Problem}

\usepackage{stfloats}
\usepackage{balance}

%% file: macro.tex
\definecolor{FDyellow}{RGB}{229,188,85} %
\definecolor{FDdark}{RGB}{27,67,150}   %
\definecolor{FDlight}{RGB}{115, 145, 192}  %
\definecolor{FDblue}{RGB}{46,91,161}    %
\definecolor{FDgreen}{RGB}{0,127,128}   %
\definecolor{FDorange}{RGB}{218,76,37} %
\definecolor{FDred}{RGB}{234,50,35}     %

\definecolor{citecolor}{RGB}{34,139,34}
\definecolor{mydarkblue}{rgb}{0,0.08,1}
\definecolor{mydarkgreen}{rgb}{0.02,0.6,0.02}
\definecolor{mydarkred}{rgb}{0.8,0.02,0.02}
\definecolor{mydarkorange}{rgb}{0.40,0.2,0.02}
\definecolor{mypurple}{RGB}{111,0,255}
\definecolor{myred}{rgb}{1.0,0.0,0.0}
\definecolor{mygold}{rgb}{0.75,0.6,0.12}
\definecolor{myblue}{rgb}{0,0.2,0.8}
\definecolor{mydarkgray}{rgb}{0.,0.2,0.2}

\definecolor{lightred}{RGB}{255,235,235}
\definecolor{lightgreen}{RGB}{235,255,235}
\definecolor{lightblue}{RGB}{235,235,255}
\definecolor{lightcyan}{RGB}{235,255,255}
\definecolor{lightmagenta}{RGB}{255,235,255}
\definecolor{lightyellow}{RGB}{255,255,235}

\definecolor{qxkcolor}{RGB}{215,235,255}
\definecolor{softmaxcolor}{RGB}{230,235,255}
\definecolor{probxvcolor}{RGB}{255,255,235}

\definecolor{topkcolor}{RGB}{255,235,235}
\definecolor{zecolor}{RGB}{255,255,235}
\definecolor{dynacolor}{RGB}{235,255,255}

\definecolor{reviewcolor}{RGB}{0,0,200}

\newcommand{\SysPartName}{SynerPart\xspace}
\newcommand{\SysPartTitle}{\SysPartName : System-Performance- and Physical-Design-Guided SoC Partitioning for 2.5D Integration}
\newcommand{\AlgName}{CO-SIGNBO\xspace}
\newcommand{\svtogemv}{SV2Gem5\xspace}
\newcommand{\evaluator}{COMPASS\xspace}

%% file: docs/0_authors.tex
\author{

    \IEEEauthorblockN{
        Jinhong Huang$^{1}$,
        Boxiang Song$^{1}$,
        Chengkai Zhu$^{1}$,
        Yiyang Zhao$^{1}$,
        Liangji Wu$^{1}$, 
        Xiao Tian$^{1}$, \\
        Keren Zhu$^{1}$,
        Rongliang Fu$^{2}$,
        Chen Bai$^{1}$,
        Changhao Yan$^{1}$,
        Xuan Zeng$^{1}$
    }
    \IEEEauthorblockA{
        $^{1}$Fudan University, Shanghai, China \\
        $^{2}$The Chinese University of Hong Kong, Hong Kong, China
    }

}

%% file: docs/1_abstract.tex
\begin{abstract}

Chiplet partitioning determines how modules are grouped across dies and simultaneously impacts manufacturing cost and system performance.
Jointly optimizing both requires establishing correspondences between RTL and architectural levels. 
However, RTL modules cannot be directly mapped to architectural simulation models, making system-level performance feedback difficult to use for partitioning decisions.
Consequently, existing methods rely on static metrics such as cut size or interface width, which cannot capture the actual impact of partitioning on application performance.
Effective partitioning instead requires exposing runtime cross-die traffic contention and physical die geometry directly to the search, while finding high-quality chiplet counts and module groupings within very few expensive evaluations. 
We propose \SysPartName, a closed-loop SoC partitioning framework for 2.5D integration that incorporates physical planning and architectural simulation into partitioning optimization to jointly determine chiplet count and module assignment.
Through automated RTL-to-gem5 mapping, we identify cross-chiplet communications and configure die-to-die~(D2D) delays from macro--chiplet co-placement onto the corresponding coherent links. 
Architectural simulation then evaluates how each partition and its physical realization affect workload execution time to guide partitioning, closing the loop between physical design and system performance.
To search efficiently under expensive evaluations, we develop \AlgName, a Bayesian optimization method built on label-invariant co-assignment matrices that reuses evaluations across chiplet counts while modeling count-specific behavior. 
Experimental results show that the generated gem5 models match RTL cycle counts with a 0.979 correlation, and that on four multi-chiplet benchmarks, \SysPartName achieves geometric-mean reductions of 65.5--77.1\% in D2D-induced cycle overhead and 7.5--11.7\% in estimated production cost compared to prior chiplet frameworks.

\end{abstract}



%% file: docs/2_introduction.tex
\section{Introduction}\label{article:intro}

Chiplet-based integration extends scaling beyond the limits of monolithic integration by improving silicon yield and reducing manufacturing cost~\cite{2024-ispd-hi_pd_challenge-ywchang, 2025-aspdac-survey-beiyu, 2023-ispd-chiplet-eda-survey, 2022-dac-chiplet-costmodel}. In system-on-chip~(SoC) disaggregation, realizing these benefits requires jointly determining the chiplet count and module assignment~\cite{2025-dac-invited-eda-heterogeneous, 2026-todaes-chiplet-design-automation, 2026-islped-astco}. Finer-grained disaggregation can improve die yield but adds die-to-die~(D2D) interfaces, packaging overhead, and cross-die communication latency~\cite{2022-dac-chiplet-costmodel, 2023-dac-chiplet-costmodel, 2020-tvlsi-ip_reuse-sungkyulim, 2021-tcpmt-chiplet_package_co-opt}. 
Because a partition determines both die geometry and cross-die traffic, manufacturing costs and workload performance are tightly coupled~\cite{2020-tcad-chipletplace-Andrew_B_K}.

\begin{figure}
    \centering
    \includegraphics[width=0.98\linewidth]{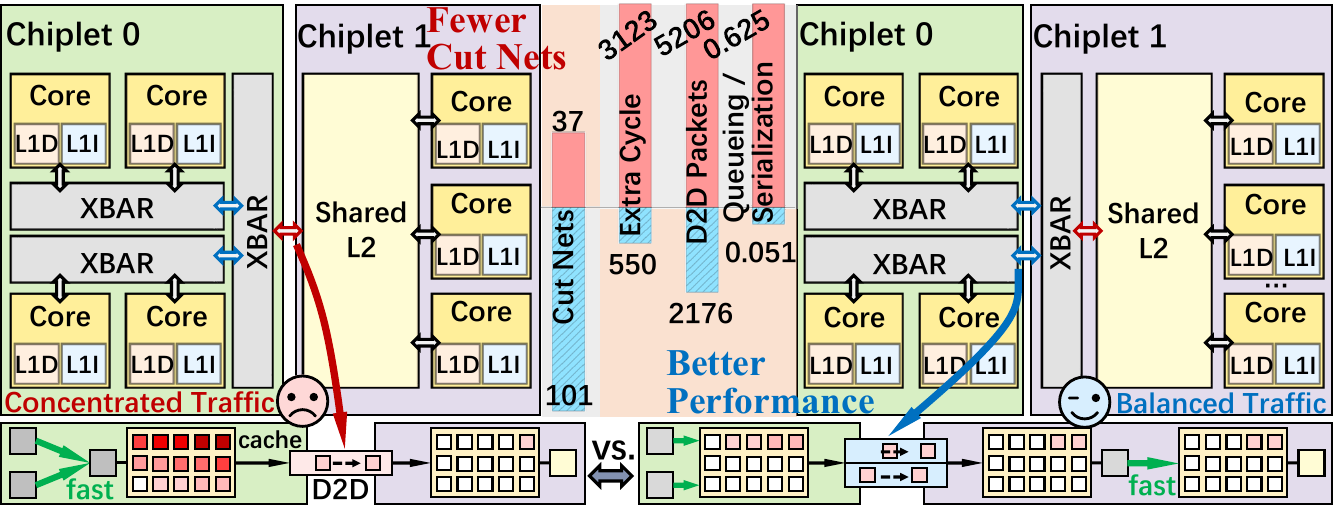}
    \caption{The left partition cuts fewer nets but incurs greater D2D queueing and cycle overhead than the right partition.}
    \label{fig:motivation}
\end{figure}

Existing partitioners rely primarily on static netlist metrics such as cut size or interface width, which cannot capture runtime traffic criticality.
As shown in Figure~\ref{fig:motivation}, a partition with a smaller cut width can behave much worse if the paths it cuts carry heavier traffic or lie on latency-critical paths, and parallel workloads amplify this effect.
Cutting cache-coherence, synchronization, or shared-memory paths can cause severe packet serialization and queueing contention on bandwidth-limited D2D links~\cite{2023-mlsys-inference-scaling, 2025-icml-tensor-Parallelism}, while the physical distance between chiplets further affects link latency~\cite{2026-isca-omelet, 2026-isca-dice}. 
For example, in our two-chiplet experiments on an eight-core CPU, a partition that cuts only 37 nets along coherence-critical paths incurs $5.7\times$ the D2D cycle overhead of an alternative that cuts 101 less-contended nets. 
Minimizing cut nets alone can therefore hurt performance, and effective partitioning requires direct feedback from physical placement and workload execution.

\input{tabs/baseline_cmp.tex}

However, existing automated flows have yet to close this loop during partitioning (Table~\ref{tab:related_work_comparison}). Most existing methods optimize for cost and reuse~\cite{2024-aspdac-chipletizer, 2025-tcad-chipletizer2.0}, physical feasibility~\cite{2026-todaes-chipletpart}, package planning~\cite{2013-dac-chipletplace-sa, 2022-iccad-chipletplace-mp-package-co-design, 2022-iccad-gia}, or placement-coupled decomposition~\cite{2025-iccad-p2p-chiplet, 2026-dac-chiplanner}, but remain unaware of dynamic workload behavior. Floorplet~\cite{2024-tcad-chipletplace-mp-floorplet} introduces gem5 performance profiling but optimizes chiplet placement only after the partition has been fixed. 
Placement can shorten cross-die links but cannot undo poor module separation. 
\textbf{System simulation is largely absent from partitioning because of a fundamental cross-layer gap}: partitioners operate on fine-grained register-transfer level~(RTL) netlists, while architectural simulators model coarse-grained behavioral objects such as cores, caches, and crossbars. Without an RTL-to-architecture mapping and partition-specific floorplanning, a partitioner can neither instantiate an executable simulation model nor determine realistic D2D link delays.

Closing this loop introduces three interrelated challenges. 
\textbf{First}, evaluating each candidate partition relies on consistent representations across the RTL hierarchy, the synthesized netlist, and the architectural simulator; otherwise, physical and performance feedback will evaluate mismatched designs. 
\textbf{Second}, die shapes and positions determine both manufacturing cost and D2D link delays. Therefore, each candidate partition requires rapid physical realization before architectural simulation can measure link contention and execution time. 
\textbf{Third}, co-placement and full-system simulation make each evaluation expensive. At the same time, jointly varying the chiplet count and module assignment creates a combinatorial, variable-dimension space with redundancy under chiplet relabeling, requiring high sample efficiency under a tight evaluation budget.

The main contributions are summarized as follows:
\begin{itemize}
    \item We propose \SysPartName, a closed-loop SoC partitioning framework that jointly optimizes chiplet count and module assignment. By embedding physical planning and architectural simulation into the search loop, it guides partitioning directly with runtime D2D contention and die geometry.
    \item \textbf{Partition-consistent cross-stack modeling.} \svtogemv maps the SystemVerilog hierarchy and synthesized physical data to gem5 architecture objects. Candidate partitions are thus instantiated consistently for physical planning and simulation.
    \item \textbf{Physically grounded candidate evaluation.\!} \evaluator realizes each partition via GPU-accelerated macro--chiplet co-placement and linear programming~(LP)-based legalization. The resulting floorplan determines system cost and D2D link delays, configuring coherent gem5 links to measure workload execution time.
    \item \textbf{Bayesian optimization over variable-cardinality partitions.} \AlgName represents partitions using label-invariant co-assignment matrices. It combines shared and count-specific Gaussian process~(GP) kernels and adopts a count-aware acquisition strategy to search efficiently across different chiplet counts and module assignments.
    \item \textbf{Experimental results} show that in RTL-to-architecture comparisons, the models generated by \svtogemv match RTL operation counts and achieve a 0.979 Pearson correlation in execution cycles, and that across four multi-chiplet benchmarks \SysPartName reduces the geometric-mean D2D-induced cycle overhead by 65.5--77.1\% and the estimated production cost by 7.5--11.7\% compared with baseline flows.
\end{itemize}

%% file: tabs/baseline_cmp.tex
\begin{table}[t]
    \centering
    \caption{Comparison with representative partitioning frameworks.}
    \label{tab:related_work_comparison}
    \scriptsize
    \setlength{\tabcolsep}{2.2pt}
    \renewcommand{\arraystretch}{0.8}
    \begin{tabular}{lcccccc}
    \toprule
    \textbf{Framework} &
    \textbf{$\kappa$-S}$^{a}$ &
    \textbf{MCCP}$^{b}$ &
    \textbf{F-D2D}$^{c}$ &
    \textbf{SysSim}$^{d}$ &
    \textbf{P$\rightarrow$Part}$^{e}$ &
    \textbf{S$\rightarrow$Part}$^{f}$ \\
    \midrule
    Chipletizer~\cite{2024-aspdac-chipletizer}
    & $\checkmark$ & $\times$ & $\times$ & $\times$ & $\times$ & $\times$ \\
    Chipletizer~2.0~\cite{2025-tcad-chipletizer2.0}
    & $\checkmark$ & $\times$ & $\times$ & $\times$ & $\checkmark$ & $\times$ \\
    ChipletPart~\cite{2026-todaes-chipletpart}
    & $\checkmark$ & $\times$ & $\times$ & $\times$ & $\checkmark$ & $\times$ \\
    MCP~\cite{2013-dac-chipletplace-sa}
    & $\times$ & $\checkmark$ & $\times$ & $\times$ & $\times$ & $\times$ \\
    MP CoD~\cite{2022-iccad-chipletplace-mp-package-co-design}
    & $\times$ & $\checkmark$ & $\times$ & $\times$ & $\checkmark$ & $\times$ \\
    P2P-Chiplet~\cite{2025-iccad-p2p-chiplet}
    & $\times$ & $\times$ & $\times$ & $\times$ & $\checkmark$ & $\times$ \\
    ChiPlanner~\cite{2026-dac-chiplanner}
    & $\times$ & $\times$ & $\checkmark$ & $\times$ & $\checkmark$ & $\times$ \\
    Floorplet~\cite{2024-tcad-chipletplace-mp-floorplet}
    & $\times$ & $\times$ & $\checkmark$ & $\checkmark$ & $\times$ & $\times$ \\

    \midrule
    \textbf{SynerPart}
    & $\checkmark$ & $\checkmark$ & $\checkmark$ & $\checkmark$ & $\checkmark$ & $\checkmark$ \\
    \bottomrule
    \end{tabular}
    
    \vspace{1pt}
    \parbox{\columnwidth}{\scriptsize
    $^{a}$ $\kappa$-S: chiplet-count search;
    $^{b}$MCCP: macro--chiplet co-placement;
    $^{c}$F-D2D: floorplan-derived D2D-delay modeling;
    $^{d}$SysSim: system-level simulation;
    $^{e}$P$\rightarrow$Part: physical feedback guides partition;
    $^{f}$S$\!\rightarrow$Part: system-level performance feedback guides partition.
    }
\end{table}

%% file: docs/3_formulation.tex
\begin{figure*}[t]
    \centering
    \includegraphics[width=0.98\textwidth]{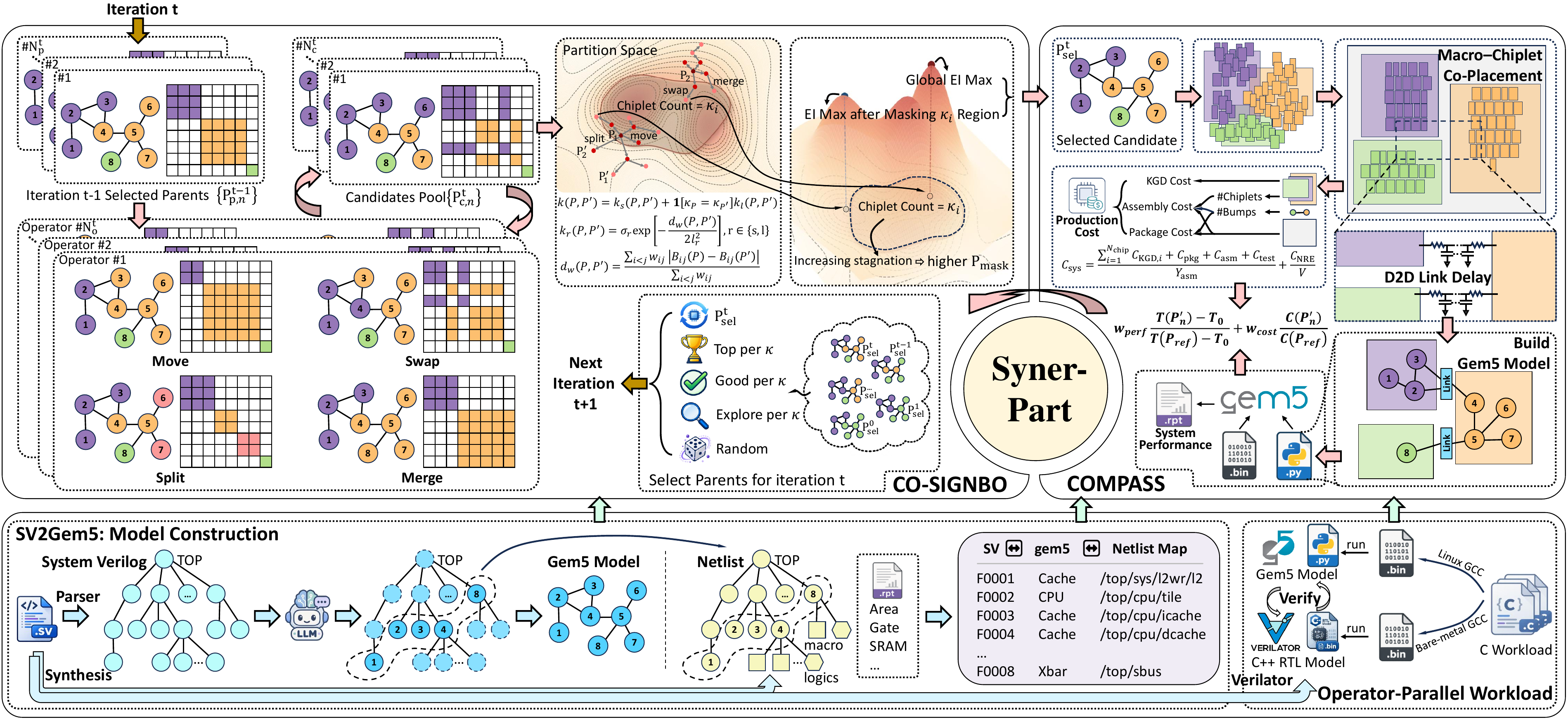}
    \caption{Overview of \SysPartName. Models constructed from the design support candidate-specific co-placement, cost estimation, and workload simulation. Their feedback guides \AlgName in optimizing chiplet count and module assignment.}
    \label{fig:framework}
\end{figure*}




\section{Overview of the \SysPartName Framework}\label{article:framework}


We propose \SysPartName, a closed-loop SoC partitioning framework jointly guided by physical planning and architectural simulation. Rather than scoring candidate partitions by static netlist metrics, \SysPartName evaluates each candidate through its physical realization and the simulated execution of the target workload, and uses this joint performance--cost feedback to drive the partition search.
We formalize this optimization problem as follows.

\begin{definition}[Chiplet Partitioning Optimization]\label{article:framework:problem}
Given an SoC described in SystemVerilog and a target workload, let $V=\{v_1,\ldots,v_N\}$ denote the frontiers identified by \svtogemv, i.e., hardware blocks with corresponding gem5 models, such as processors, caches, and interconnects (Section~\ref{article:benchmark:sv2gem5}). A candidate partition $P=\{V_1,\ldots, V_{\kappa}\}$ assigns the frontiers to $\kappa$ chiplets, where the subsets are nonempty, disjoint, and cover $V$. Both $\kappa$ and the frontier assignment are design variables. Let $\mathcal{P}$ denote the feasible partition space, defined by the allowed chiplet-count range and the constraint that each processor and its private L1 caches reside on the same chiplet; $\kappa=1$ is the monolithic design.
We seek the partition that minimizes a weighted performance--cost objective:
\begingroup\small
\begin{equation}
\begin{aligned}
    &\qquad\qquad\min_{P\in\mathcal{P}}\;F(P),\\
    &F(P)=w_{\mathrm{perf}}\widehat{T}(P) + w_{\mathrm{cost}}\widehat{C}(P),
\end{aligned}
\label{eq:partition_objective}
\end{equation}
\endgroup
where $\!\widehat{T}(\!P)\!$ and $\!\widehat{C}(\!P)\!$ are the normalized D2D-induced execution overhead and system cost, respectively. 
The nonnegative weights sum to one and set the relative importance of performance and cost. 
Evaluating $\widehat{T}(P)$ uses an architectural simulator such as gem5 to model cores, caches, and interconnects and measure binary execution cycles. Therein, modeling cross-chiplet links as 2.5D D2D interfaces captures trace propagation, serialization, and contention queueing.
Section~\ref{article:benchmark} details how $\!\widehat{T}(\!P)\!$ and $\!\widehat{C}(\!P)\!$ are evaluated and normalized.
\end{definition}

Figure~\ref{fig:framework} shows the one-time model-construction stage and the partition search--evaluation loop.

\textit{Model construction.}
\svtogemv constructs a gem5 model from the RTL hierarchy and maps synthesized connectivity, logic area, and macro information onto the same hierarchy, so that every candidate partition is instantiated consistently in both domains (Section~\ref{article:benchmark:sv2gem5}). These models and the workload binaries are built once and reused across candidates.

\textit{Candidate evaluation.}
For each candidate $P$, \evaluator constructs a physical realization through macro--chiplet co-placement and LP-based legalization (Section~\ref{article:benchmark:compass_mccoplace}). The floorplan determines the cost $C(P)$ and the D2D delays of coherent gem5 links, on which the workload binary is executed to measure $T(P)$ (Section~\ref{article:benchmark:compass_evaluate}).

\textit{Partition search.}
\AlgName proposes candidates by varying chiplet count and frontier assignment (Section~\ref{article:algorithm}); each objective $F(P)$ returned by \evaluator updates the surrogate model until the evaluation budget is exhausted.

%% file: docs/4_benchmark.tex
\section{Partition Evaluation}\label{article:benchmark}
This section introduces \svtogemv for constructing consistent physical and architectural representations of the same design~(Section \ref{article:benchmark:sv2gem5}), followed by \evaluator for evaluating partition cost and workload performance through macro--chiplet co-placement and simulation~(Sections \ref{article:benchmark:compass_mccoplace} and \ref{article:benchmark:compass_evaluate}).

\subsection{\svtogemv: Design Mapping and Model Construction}\label{article:benchmark:sv2gem5}

\svtogemv extracts a compact instance hierarchy from the SystemVerilog design and provides it with a catalog of supported gem5 models to an LLM that proposes hierarchy nodes and their model roles, such as processors, caches, and interconnects.
After their identifiers and roles are checked against the hierarchy and catalog, the validated nodes, termed \emph{frontiers}, are instantiated and connected as gem5 objects to form an executable architectural model.

Using frontier identifiers and hierarchy paths, \svtogemv associates synthesized connectivity, logic area, and macro information with the corresponding RTL regions and gem5 objects.
Logic without a gem5 counterpart is recorded as residual nodes, one per maximal uncovered subtree plus the uncovered logic of ancestor nodes, so that frontier and residual nodes cover the synthesized design completely and without overlap; \evaluator later assigns residual nodes to chiplets by connectivity.
For physical modeling, the hierarchy is expanded down to individual macros or macro-free modules, and each macro-free module is aggregated into a \emph{logic cluster} that retains its standard-cell area and connectivity.

For validation, the same C workload source is compiled into a Linux binary for gem5 syscall emulation and a bare-metal binary for a Verilator-based RTL simulator, which serves as the reference for functional consistency and execution-time trends (Section~\ref{article:experiment:consistency}).


\subsection{Macro--Chiplet Co-Placement}\label{article:benchmark:compass_mccoplace}

Given a partition $P$ of the frontiers, \evaluator greedily assigns the residual logic to chiplets based on connectivity.
Let $\mathcal{M}$ and $\mathcal{L}$ denote the sets of macros and logic clusters extracted in Section~\ref{article:benchmark:sv2gem5}, respectively.
Each macro $m_i\!\in\!\mathcal{M}$ has fixed dimensions $(w_{m_i},h_{m_i})$ and a movable center $(x_{m_i},y_{m_i})$.
Each logic cluster $l_i\!\in\!\mathcal{L}$ has standard-cell area $A_{l_i}$ and is represented by a point at $(x_{l_i},y_{l_i})$.
Each chiplet $k$ has a variable center $(X_k,Y_k)$ and adjustable dimensions $(W_k,H_k)$. We write $g_{x,m_i}$ for a contribution acting on $x_{m_i}$ and $g_{X,k}$ for one acting on $X_k$;
vertical $y,Y,H$ terms follow analogously. 

\begin{figure}[t]
    \centering
    \includegraphics[width=0.98\columnwidth]{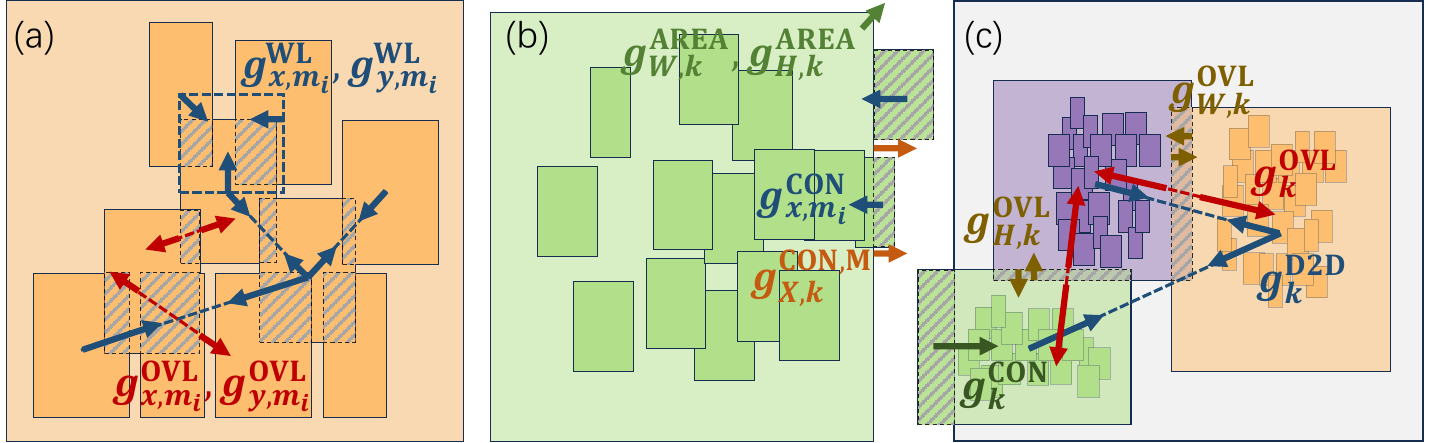}
    \caption{Gradient-driven interactions: (a) macro--macro, (b) macro--chiplet, and (c) chiplet--chiplet.}
    \label{fig:macro_chiplet_gradient}
\end{figure}

We organize the co-placement gradients and geometric corrections into three levels, as shown in Figure~\ref{fig:macro_chiplet_gradient}: interactions among macros and logic clusters, coupling between chiplets and their assigned macros and logic clusters, and interactions among chiplets.

\subsubsection{Macro and Logic-Cluster Interactions}

Let $\mathcal{E}$ denote the intra- and inter-chiplet nets connecting macro centers and logic-cluster points, with bit width $\omega_e$ for each net $e\in\mathcal{E}$. 
To minimize bit-width-weighted half-perimeter wirelength (HPWL), we apply its subgradient $g_{x,m_i}^{\mathrm{WL}}$ and $g_{y,m_i}^{\mathrm{WL}}$ directly: each net contributes $+\omega_e$ to its maximum-$x/y$ terminal and $-\omega_e$ to its minimum-$x/y$ terminal.

To enforce non-overlap with required spacing $d_{\mathrm{m}}$ between macros $m_i,m_j$ on the same chiplet, whenever their horizontal and vertical penetration depths are both positive, the pair is separated along the axis of smaller penetration. Each such pair applies equal and opposite repulsion contributions $g_{x,m_i}^{\mathrm{OVL}}$ (or $g_{y,m_i}^{\mathrm{OVL}}$) proportional to the orthogonal penetration depth.

\subsubsection{Chiplet--Macro/Logic-Cluster Coupling}

Let $\mathcal{M}_k$ and $\mathcal{L}_k$ denote the macros and logic clusters assigned to chiplet $k$. Containment couples macro and logic-cluster positions to chiplet translation and expansion. For a macro $m_i\!\in\!\mathcal{M}_k$, its left and right overflows are
\begingroup\small
\begin{equation}
\begin{aligned} o_{m_i}^{\mathrm{L}}&=\max\left(X_k-W_k/2-(x_{m_i}-w_{m_i}/2),0\right),\\ o_{m_i}^{\mathrm{R}}&=\max\left(x_{m_i}+w_{m_i}/2-(X_k+W_k/2),0\right). \end{aligned}
\label{eq:compass_containment_overflow}
\end{equation}
\endgroup
The horizontal macro-position contribution is $g_{x,m_i}^{\mathrm{CON}}=o_{m_i}^{\mathrm{R}}-o_{m_i}^{\mathrm{L}}$, which moves the macro inward under the negative update direction.

Containment violations also produce chiplet-position and size contributions. Chiplet dimensions are updated in the logarithmic domain~\cite{2007-oe-geometric-programming}: $g_{W,k}$ and $g_{H,k}$ act on $\log W_k$ and $\log H_k$. The macro-induced chiplet contributions are
\begingroup\small
\begin{equation}
\begin{aligned} g_{X,k}^{\mathrm{CON,M}}&=-\alpha_X^{\mathrm{CON}}\sum\nolimits_{m_i\in\mathcal{M}_k}(o_{m_i}^{\mathrm{R}}-o_{m_i}^{\mathrm{L}}),\\ g_{W,k}^{\mathrm{CON,M}}&=-\alpha_W^{\mathrm{CON}}\sum\nolimits_{m_i\in\mathcal{M}_k}(o_{m_i}^{\mathrm{L}}+o_{m_i}^{\mathrm{R}}), \end{aligned}
\label{eq:compass_containment_response}
\end{equation}
\endgroup
where $\alpha_X^{\mathrm{CON}}$ and $\alpha_W^{\mathrm{CON}}$ are step weights. The first term shifts the chiplet toward protruding macros, and the second expands it; equal overflows on opposite sides cancel in translation but add in expansion. Logic-cluster containment follows analogously with zero size and is accumulated.

The required area of chiplet $k$ is the total area of its assigned macros, logic clusters, and D2D interfaces:
\begingroup\small
\begin{equation}
A_k^{\mathrm{req}}=\sum_{m_i\in\mathcal{M}_k}A_{m_i}+\sum_{l_i\in\mathcal{L}_k}A_{l_i}+\sum_{k'\in\mathcal{C}_k}(N_{k,k'}a_{\mathrm{PHY}}+a_{\mathrm{ctrl}}),
\label{eq:compass_required_area}
\end{equation}
\endgroup
where $A_{m_i}=w_{m_i}h_{m_i}$, $\mathcal{C}_k$ is the set of chiplets connected to $k$, $N_{k,k'}$ is the number of D2D lanes required by the aggregate connection width between $k$ and $k'$, and $a_{\mathrm{PHY}}$ and $a_{\mathrm{ctrl}}$ are the PHY area per lane and the controller area per endpoint. 
The area update contribution combines expansion and contraction:
\begingroup\small
\begin{equation}
g_{W,k}^{\mathrm{AREA}}=\max(\frac{W_kH_k}{A_k^{\mathrm{req}}}-\rho_{\max},0)-\max(\rho_{\min}-\frac{W_kH_k}{A_k^{\mathrm{req}}},0),
\label{eq:compass_area_expansion}
\end{equation}
\endgroup
where $\rho_{\min}$ and $\rho_{\max}$ are the lower and upper area-ratio thresholds. With $g_{H,k}^{\mathrm{AREA}}\!=\!g_{W,k}^{\mathrm{AREA}}$, it expands chiplets below the lower threshold, contracts those above the upper threshold, and vanishes in between.

\subsubsection{Inter-Chiplet Interactions}

For chiplets $k$ and $k'$, let $\omega_{k,k'}$ denote their aggregate connection width and $d_{k,k'}$ their Euclidean center distance. The horizontal connectivity contribution is
\begingroup\small
\begin{equation}
g_{X,k}^{\mathrm{D2D}}=\sum\nolimits_{k'\ne k}\log(1+\omega_{k,k'})\frac{X_k-X_{k'}}{\max(d_{k,k'},\epsilon)},
\label{eq:compass_chiplet_attraction}
\end{equation}
\endgroup
where $\epsilon\!\!>\!\!0$ prevents division by zero. Logarithmic weighting limits the dominance of wide connections while preserving width order.

Chiplet overlap produces both translation and contraction contributions. During analytical placement with zero inter-chiplet spacing, chiplets $k$ and $k'$ have penetration depths $\delta_{k,k'}^{X}=(W_k+W_{k'})/2-|X_k-X_{k'}|$ and $\delta_{k,k'}^{Y}=(H_k+H_{k'})/2-|Y_k-Y_{k'}|$. When both are positive, the pair is separated along the axis with smaller penetration.

Let $\mathcal{N}_k^X$ contain the chiplets selected for horizontal separation from chiplet $k$. The horizontal position and width contributions are
\begingroup\small
\begin{equation}
g_{X,k}^{\mathrm{OVL}}\!\!=\!-\sum\nolimits_{k'\in\mathcal{N}_k^X}\!\operatorname{sgn}(X_k\!-\!X_{k'})\delta_{k,k'}^{Y}, \;
g_{W,k}^{\mathrm{OVL}}\!\!=\!\!\sum\nolimits_{k'\in\mathcal{N}_k^X}\!\delta_{k,k'}^{X},
\label{eq:compass_chiplet_separation}
\end{equation}
\endgroup
which contracts both chiplets along the separation axis, complementing their opposing translations.

\subsubsection{LP-Based Legalization}

We build horizontal and vertical separation graphs from the analytical layout to express non-overlap requirements as linear constraints. For macros in each chiplet, a horizontal edge $m_i\rightarrow m_j$ places $m_i$ to the left of $m_j$ with spacing $d_{\mathrm{m}}$, imposing $x_{m_j}-x_{m_i}\ge(w_{m_i}+w_{m_j})/2+d_{\mathrm{m}}$; vertical edges are defined analogously. Each macro pair is assigned to the axis with the larger clearance (or smaller deficit) in the analytical layout, with edge directions following boundary orderings along that axis.

After removing transitively redundant edges, the macro graphs determine the horizontal and vertical spans required within each chiplet. Chiplet dimensions are adjusted to fit these spans and meet area and aspect-ratio bounds, and are then fixed to construct chiplet-level separation graphs using the same axis-selection rule and inter-chiplet spacing.

Containment constraints link both graph levels under the fixed partition. For macro $m_i\in\mathcal{M}_k$, $X_k-(W_k-w_{m_i})/2+d_{\mathrm{m}}\le x_{m_i}\le X_k+(W_k-w_{m_i})/2-d_{\mathrm{m}}$ couples its horizontal location to chiplet $k$, with analogous vertical bounds. Logic clusters are constrained as points inside their assigned chiplets, and chiplet outlines are bounded by the global layout region. With separation relations and chiplet dimensions fixed, these constraints form one LP per axis to jointly optimize macro locations, logic-cluster coordinates, and chiplet positions. We first minimize bit-width-weighted HPWL and then compact the chiplet bounding span while keeping HPWL within numerical tolerance of its optimum. This floorplan is used to evaluate cost and D2D delays (Section~\ref{article:benchmark:compass_evaluate}).

\subsection{Cost and Execution Evaluation}\label{article:benchmark:compass_evaluate}

\subsubsection{Cost}

The system cost is estimated from the legalized chiplet geometry as
\begingroup\small
\begin{equation}
\begin{aligned}
&C(P)=\frac{\sum_{k=1}^{\kappa}C_k^{\mathrm{KGD}}+C_{\mathrm{pkg}}+C_{\mathrm{asm}}+C_{\mathrm{test}}}{Y_{\mathrm{asm}}}+\frac{C_{\mathrm{NRE}}}{n_{\mathrm{prod}}},\\
&C_k^{\mathrm{KGD}}=\frac{C_{\mathrm{wafer}}/n_{\mathrm{wafer}}(A_k)+C_{\mathrm{probe}}+C_{\mathrm{dice}}}{Y_k^{\mathrm{die}}}.
\end{aligned}
\label{eq:compass_system_cost}
\end{equation}
\endgroup
Here, $C_k^{\mathrm{KGD}}$ is the known-good-die cost of chiplet $k$; $A_k=W_kH_k$ is its area in the legalized floorplan, which covers $A_k^{\mathrm{req}}$ including D2D interfaces; $n_{\mathrm{wafer}}(A_k)$ is the number of dies per wafer; and $Y_k^{\mathrm{die}}$ is the die yield. $C_{\mathrm{wafer}},C_{\mathrm{probe}},C_{\mathrm{dice}}$ are wafer, probing, and dicing costs, respectively. $C_{\mathrm{pkg}}$ is the package cost estimated from the bounding box of the legalized chiplet floorplan; $C_{\mathrm{asm}}$ and $C_{\mathrm{test}}$ are assembly and final-test costs; and $Y_{\mathrm{asm}}$ is assembly yield. $C_{\mathrm{NRE}}$ is development cost amortized over production volume $n_{\mathrm{prod}}$. Cost-model parameters are fixed across candidates.

\subsubsection{Delay}

The legalized chiplet positions and dimensions also determine the geometric contribution to D2D link delay. For connected chiplets $k,k'$, let $L_{k,k'}$ denote the shortest Euclidean distance between their rectangular boundaries. We estimate the link delay as
\begingroup\small
\begin{equation}
\tau_{k,k'}=\tau_{\mathrm{PHY}}+\tfrac12(r_{\mathrm w}L_{k,k'})(c_{\mathrm w}L_{k,k'}),
\label{eq:compass_link_delay}
\end{equation}
\endgroup
where $\tau_{\mathrm{PHY}}$ is the fixed interface overhead and $r_{\mathrm w},c_{\mathrm w}$ are wire resistance and capacitance per unit length. This early-stage RC model translates the candidate-specific floorplan into link delays for workload simulation.

\subsubsection{Binary Execution}

Using the delays $\tau_{k,k'}$ from Eq.~\eqref{eq:compass_link_delay}, \evaluator instantiates coherent D2D links on the cross-chiplet edges of the candidate's gem5 model. The links carry requests, responses, and snoop traffic, while intra-chiplet connections remain unchanged. 
Logical links between the same chiplet pair share one interface of $N_{k,k'}$ lanes (Eq.~\eqref{eq:compass_required_area}), modeling packet serialization and contention.

The same precompiled RISC-V workload binary is executed with identical inputs on each candidate-specific model. The workload-reported cycle count $T(P)$ measures execution under the communication delays and contention introduced by the partition.

\subsubsection{Objective Calculation}

The simulated cycle count $T(P)$ and estimated production cost $C(P)$ are converted into normalized execution-overhead and cost terms:
\begingroup\small
\begin{equation}
\widehat T(P)=\frac{T(P)-T_0}{T(P_{\mathrm{ref}})-T_0},\qquad \widehat C(P)=\frac{C(P)}{C(P_{\mathrm{ref}})},
\label{eq:compass_evaluation_normalization}
\end{equation}
\endgroup
where $T_0$ is measured on the original topology without added D2D links, and $P_{\mathrm{ref}}$ is the common reference partition shared by all search methods, with $T(P_{\mathrm{ref}})>T_0$. Substituting these terms into Eq.~\eqref{eq:partition_objective} yields $F(P)$, which is returned to the partition search.

%% file: docs/5_algorithm.tex
\section{\AlgName: Bayesian Optimization for Variable-Cardinality Chiplet Partitioning}\label{article:algorithm}

The evaluation makes each candidate expensive, and the coupled space of chiplet counts and module assignments is large, redundant under label permutation, and variable in dimension. \AlgName addresses these challenges through a label-invariant co-assignment representation, a kernel that transfers evaluations across counts while modeling count-dependent behavior, and count-aware acquisition that balances exploitation within counts and exploration across counts.

\subsection{Label-Invariant Representation and Partition Distance}



Each candidate partition assigns the $N$ frontiers to chiplets. Labeling $(v_1,v_2,v_3,v_4)$ as $(1,1,2,2)$ or $(2,2,1,1)$ yields the same partition, as both group $v_1$ with $v_2$ and $v_3$ with $v_4$. We encode these groupings via a co-assignment matrix $B(P)\!\in\!\{0,\!1\}^{N\times N}$, where $B_{ij}(P)\!=\!1$ if $v_i$ and $v_j$ share a chiplet and $0$ otherwise. This matrix is invariant to chiplet relabeling and keeps a fixed $N\times N$ dimension as the chiplet count varies.
We quantify partition distance via weighted differences in pairwise co-assignment. For partitions $P$ and $Q$,

\begingroup\small
\begin{equation}
d(P,Q)=\frac{\sum\nolimits_{i<j}w_{ij}\lvert B_{ij}(P)-B_{ij}(Q)\rvert}{\sum\nolimits_{i<j}w_{ij}},
\label{eq:cosignbo_distance}
\end{equation}
\endgroup
where $w_{ij}=0.5+s_{ij}/s_{\max}$, $s_{ij} \ge 0$ is the total bit width of nets incident on both frontiers $v_i$ and $v_j$, and $s_{\max}=\max_{i<j}s_{ij}$. Changes in strongly connected frontier pairs therefore contribute more heavily to the distance. 
This distance feeds into radial basis function (RBF) kernels for surrogate modeling across chiplet counts.

\subsection{Shared and Count-Specific Surrogate Modeling}

A partition with four chiplets can share many module groupings with a three-chiplet or five-chiplet alternative. We therefore use a composite kernel that transfers evaluations across chiplet counts while allowing count-dependent behavior:
\begingroup\small
\begin{equation}
\begin{aligned}
k(P,\!Q)\!\!=\!\!\sigma_s^2\exp\!\left[\!-\frac{d(P,\!Q)}{2\ell_s^2}\!\right]
\!\!+\!\!\mathbf{1}\bigl[\!\kappa(P)\!\!=\!\!\kappa(Q)\!\bigr]\sigma_l^2 \exp\!\left[\!-\frac{d(P,\!Q)}{2\ell_l^2}\!\right].
\end{aligned}
\label{eq:cosignbo_kernel}
\end{equation}
\endgroup
Here, $\kappa(P)=|P|$ denotes the chiplet count. 
The first component captures cross-count similarities in module grouping between any two candidates; the second adds covariance for partitions with the same count, so within-count predictions combine shared structural patterns with count-specific tendencies. Feasible observations of $F(P)$ are standardized to zero mean and unit variance before GP fitting. The kernel amplitudes $\sigma_s^2,\sigma_l^2$, length scales $\ell_s,\ell_l$, and observation noise variance are fitted by marginal likelihood. Each call returns a predictive mean $\mu(P)$ and standard deviation $\sigma(P)$ for an unevaluated candidate, used to compute its acquisition score.

\subsection{Candidate Generation and Count-Aware Acquisition}

Expected improvement (EI) quantifies the predicted gain and uncertainty of each unevaluated candidate. For minimization,

\begingroup\small
\begin{equation}
\mathrm{EI}(P)=(f_{\min}-\mu(P))\Phi(z)+\sigma(P)\phi(z),
\label{eq:cosignbo_ei}
\end{equation}
\endgroup
where $z=(f_{\min}-\mu(P))/\sigma(P)$, $f_{\min}$ is the best standardized observation so far, and $\Phi$ and $\phi$ are the standard normal cumulative distribution function~(CDF) and probability density function~(PDF), respectively. \AlgName generates a pool of unevaluated candidates, scores them by EI, and selects one for evaluation by \evaluator. Count-aware selection balances within-count refinement and cross-count exploration.

\textit{Adaptive neighborhood generation.}
Parent partitions include the global best partition, the best at each chiplet count, and structurally diverse high-quality alternatives. Each parent spawns candidates along operator paths of up to $D$ steps, where $D$ is the neighborhood depth. Each step applies \emph{move} or \emph{swap} to preserve the chiplet count, or \emph{split} or \emph{merge} to change it by one while keeping strongly connected frontiers together. Paths are sampled toward all target counts within $\pm D$ of the parent's count, covering both refinement within a count and transitions across counts. Duplicates and evaluated partitions are discarded, the pool scales with $D$, and random partitions across the allowed counts supplement the pool.
Depth $D\in[1,6]$ adapts to search progress from $D=3$: three consecutive improving iterations increase $D$ by one to widen the search, whereas five non-improving iterations decrease it by one for local refinement. Ten further non-improving iterations at $D=1$ reset $D$ to $3$ and re-center the neighborhood on the best partition of the least-evaluated count.

\textit{Count-aware selection.}
Let $\kappa^\star$ be the chiplet count of the current best partition and $n_\kappa$ the number of evaluated partitions at count $\kappa$. With probability $1-P_{\mathrm{mask}}$, \AlgName selects the global EI maximizer of the pool. With probability $P_{\mathrm{mask}}$, it samples a count $\kappa\neq\kappa^\star$ in the pool with probability proportional to $1/(n_\kappa+1)$ and selects the EI maximizer at that count, steering exploration toward under-sampled counts while still ranking candidates within each count by EI. Let $s$ denote consecutive non-improving iterations; $P_{\mathrm{mask}}$ is $0.05$ for $s\le10$, rises linearly to $0.25$ at $s=30$, and resets to $0.05$ ($s=0$) upon any improvement. Once the budget is exhausted, the best evaluated feasible partition is returned.

%% file: docs/6_experiment.tex
\section{Experimental Results}\label{article:experiment}

\subsection{Experimental Setup}\label{article:experiment:setup}



We evaluate \SysPartName on six Rocket-based SoCs: B8 and B16 have 8 and 16 cores sharing an L2 cache, whereas B4PL, B8PL, B16PL, and B32PL have 4, 8, 16, and 32 cores with private L2 caches. The workload is a parallel decode kernel with quantized matrix--vector multiplication and synchronization. 
Experiments run on a Linux node with dual Intel Xeon Gold 5320 CPUs (104 threads) and an NVIDIA A800 80GB GPU, using Genus with the ASAP7 PDK for synthesis, CUDA for co-placement, and CPLEX for LP legalization.

All search methods use a total budget of 200 candidate evaluations per run, with convergence curves averaged over five random seeds. 
Coherent D2D links are implemented in gem5 following~\cite{2025-date-c2c-gem5}. 
Table~\ref{tab:partition_flow_cmp} reports a single run, listing the chiplet count $\kappa$, D2D cycle overhead $\Delta T$, estimated production cost, cross-chiplet nets, inter-chiplet packets, and the ratio of link queueing to serialization ticks.

\subsection{Verilator--gem5 Performance Consistency}\label{article:experiment:consistency}

\begin{figure}[t]
    \centering
    \includegraphics[width=\columnwidth]{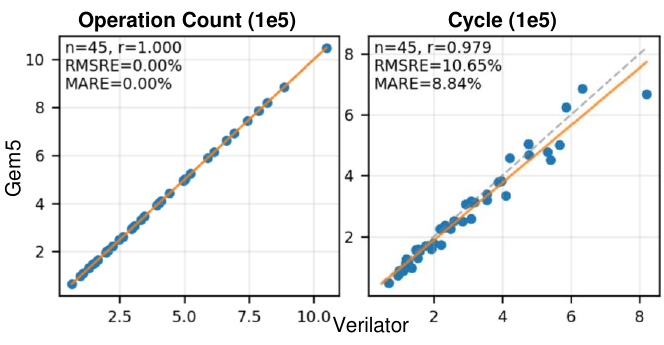}
    \caption{Verilator--gem5 comparison of the eight-core design under different partitions across 45 workload configurations: operation counts (left) and execution cycles (right).}
    \label{fig:verilator_gem5_cmp}
\end{figure}

We validate the \svtogemv-generated gem5 model against Verilator RTL simulation (Section~\ref{article:benchmark:sv2gem5}), running both under different partitions over 45 workload configurations.
As Figure~\ref{fig:verilator_gem5_cmp} shows, checksums and operation counts match in all configurations, and cycle counts exhibit a 0.979 Pearson correlation with 8.84\% mean absolute relative error, indicating that the extracted model preserves functional behavior and execution-time trends.
A separate B8 validation with fixed binaries across nine partitions shows 94.3--97.1\% agreement on pairwise cycle orderings.

\input{tabs/baseline_exp.tex}

\begin{figure}[t]
    \centering
    \includegraphics[width=0.49\textwidth]{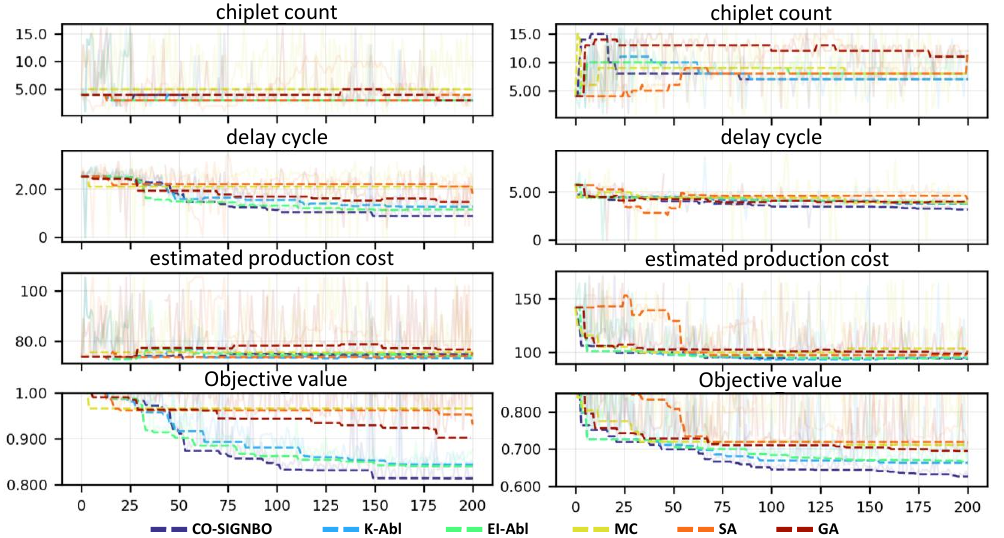}
    \caption{Convergence comparison on B16PL (left) and B32PL (right).}
    \label{fig:convergence_b16pl_b32pl}
\end{figure}

\subsection{Comparison with Existing Partitioning Methods}\label{article:experiment:flows}

We compare \SysPartName with ChipletPart~\cite{2026-todaes-chipletpart}, Floorplet~\cite{2024-tcad-chipletplace-mp-floorplet}, and P2P-Chiplet~\cite{2025-iccad-p2p-chiplet}. We run the open-source ChipletPart directly and reimplement P2P-Chiplet from the paper since it has no public code. As Floorplet is not open-source, we run its parChiplet partitioning component implemented in the ChipletPart repository and replace its subsequent simulation-guided floorplanning stages with \evaluator. We also test Bin-Abl, which runs \AlgName's search invoking neither co-placement nor gem5, replacing \evaluator feedback with cut width normalized to $P_{\mathrm{ref}}$ and the cost model without a floorplan. All final partitions are evaluated by \evaluator under the same cost model and normalization. In Table~\ref{tab:partition_flow_cmp}, \SysPartName keeps B4PL and B8PL monolithic and selects 2, 2, 3, and 7 chiplets for B8, B16, B16PL, and B32PL.

On B8, B16, B16PL, and B32PL, where all four flows select multi-chiplet designs, \SysPartName reduces the geometric-mean D2D-induced cycle overhead by 65.5\%, 69.8\%, and 77.1\% and estimated cost by 8.7\%, 7.5\%, and 11.7\% relative to ChipletPart, Floorplet, and P2P-Chiplet, respectively. Across all six benchmarks, the geometric-mean cost reductions are 5.6\%, 5.0\%, and 9.3\%.

Fewer cut nets do not imply less D2D traffic. On B8, both \SysPartName and Floorplet select two chiplets; Floorplet cuts 37 nets vs.\ 101, yet incurs 3,123 extra cycles vs.\ 550, 5,206 vs.\ 2,176 packets, and a queueing-to-serialization ratio of 0.625 vs.\ 0.051.

More chiplets can reduce both overhead and cost. On B32PL, \SysPartName selects seven chiplets, while ChipletPart and P2P-Chiplet select three and two. The seven-chiplet design reduces D2D-induced cycle overhead by 27.8\% and 21.1\% and estimated cost by 31.3\% and 36.2\%, respectively, with the area of its additional D2D interfaces included. Although it exchanges more packets, its queueing-to-serialization ratio is 7.465, compared with 29.697 and 29.733.

Bin-Abl isolates the value of physical and workload feedback. On B8, B16, B16PL, and B32PL, the full method reduces D2D-induced cycle overhead by 19.3--92.4\% relative to Bin-Abl, a geometric-mean reduction of 77.8\%. 
On B16, Bin-Abl cuts only 37 nets versus 207 for the full method, yet incurs 3,278 extra cycles versus 300. On B32PL, it selects three chiplets with 45.9\% higher cost and a queueing-to-serialization ratio of 58.262 versus 7.465. Minimizing cut width thus fails to find partitions that execute the workload efficiently.

\subsection{Search Algorithm Comparison}\label{article:experiment:search}

To isolate the search strategy's contribution, we compare \AlgName with Monte Carlo (MC) sampling, simulated annealing (SA), and a genetic algorithm (GA) using \evaluator under identical search settings. MC uniformly samples independent random partitions across allowed counts, while SA and GA share the same operators (move, swap, split, merge) as \AlgName. Figure~\ref{fig:convergence_b16pl_b32pl} shows convergence on B16PL and B32PL, where \AlgName achieves a lower final objective than all three baselines.

The largest differences emerge on B16PL and B32PL. On B16PL, \AlgName reduces D2D-induced cycle overhead by 39.2--54.8\% relative to MC, SA, and GA, while also obtaining a lower cost than all three. On B32PL, the overhead and cost reductions are 18.5--24.4\% and 5.0--9.4\%, respectively. \AlgName selects seven chiplets, compared with eight for MC, twelve for SA, and eleven for GA. SA matches the 300-cycle overhead of \AlgName on B16, and GA matches its 550-cycle overhead on B8; both achieve slightly lower estimated costs. On B8, the monolithic design selected by MC has zero D2D overhead, while the two-chiplet \AlgName design reduces cost by 21.5\% at the expense of a 550-cycle overhead.

\subsection{Ablation Studies}\label{article:experiment:ablation}

We evaluate two variants of \AlgName. 
k-Abl replaces the composite kernel in Eq.~\eqref{eq:cosignbo_kernel} with a single shared RBF kernel, removing the count-specific term. 
EI-Abl retains the composite kernel but disables count-balanced exploration, selecting candidates by global EI. 
Both variants share the candidate generator, adaptive neighborhood, allowed $\kappa$ range, and iteration budget with \AlgName.

Figure~\ref{fig:convergence_b16pl_b32pl} shows higher final objectives for k-Abl and EI-Abl on B16PL and B32PL. On B16PL, all three methods select three chiplets. The full method reduces D2D-induced cycle overhead by 23.3\% and 22.6\% relative to k-Abl and EI-Abl, at 2.1\% and 0.7\% higher cost. On B32PL, it reduces overhead by 16.3\% and 16.8\% and cost by 1.1\% and 0.8\%, respectively. Both count-specific surrogate modeling and count-balanced exploration therefore contribute to the search.

%% file: tabs/baseline_exp.tex
\begin{table*}[t]
\centering
\caption{Comparison of partitioning methods across six benchmarks.}
\label{tab:partition_flow_cmp}
\scriptsize
\setlength{\tabcolsep}{1.8pt}
\renewcommand{\arraystretch}{0.8}
\setlength{\heavyrulewidth}{0.6pt}
\setlength{\lightrulewidth}{0.35pt}
\setlength{\cmidrulewidth}{0.3pt}
\begin{tabular*}{\textwidth}{@{\extracolsep{\fill}}l*{8}{r}@{\hspace{9pt}}*{8}{r}@{}}
\toprule
& \multicolumn{8}{c}{\textbf{B4PL}, $T_0$=673,664} & \multicolumn{8}{c@{}}{\textbf{B16}, $T_0$=169,540} \\
\cmidrule(lr){2-9}\cmidrule(l){10-17}
\textbf{Method} & $\bm{\kappa}$ & $\bm{\Delta}$\textbf{T} & $\Delta$TR & \textbf{Prod. Cost} & CR & XN & Pkt & Q/S & $\bm{\kappa}$ & $\bm{\Delta}$\textbf{T} & $\Delta$TR & \textbf{Prod. Cost} & CR & XN & Pkt & Q/S \\
\midrule
\textbf{\SysPartName}   & 1 & 0      & 1           & 61.4065   & 1             & 0   & 0      & --    & 2 & \textbf{300}   & 1               & \textbf{144.5777} & 1             & 207   & 2,272  & 0.231 \\
k-Abl       & 1 & 0      & $1.000\times$ & 61.4015 & $1.000\times$ & 0   & 0      & --    & 2 & 3,191 & $10.637\times$  & 144.8706 & $1.002\times$ & 130   & 6,664  & 1.913 \\
EI-Abl      & 1 & 0      & $1.000\times$ & 61.4051 & $1.000\times$ & 0   & 0      & --    & 2 & 3,277 & $10.923\times$  & 144.9482 & $1.003\times$ & 37    & 6,863  & 1.877 \\
MC          & 1 & 0      & $1.000\times$ & 61.3933 & $1.000\times$ & 0   & 0      & --    & 2 & 7,655 & $25.517\times$  & 151.1050 & $1.045\times$ & 281   & 14,624 & 6.049 \\
SA          & 1 & 0      & $1.000\times$ & 61.4021 & $1.000\times$ & 0   & 0      & --    & 2 & 300   & $1.000\times$   & 144.5634 & $1.000\times$ & 103   & 2,272  & 0.231 \\
GA          & 1 & 0      & $1.000\times$ & 61.4055 & $1.000\times$ & 0   & 0      & --    & 2 & 370   & $1.233\times$   & \textbf{144.4648} & $0.999\times$ & 103   & 2,448  & 0.253 \\
Bin-Abl     & 1 & 0      & $1.000\times$ & 61.4021 & $1.000\times$ & 0   & 0      & --    & 2 & 3,278 & $10.927\times$  & 144.9852 & $1.003\times$ & 37    & 6,863  & 1.889 \\
ChipletPart & 1 & 0      & $1.000\times$ & 61.4047 & $1.000\times$ & 0   & 0      & --    & 2 & 371   & $1.237\times$   & 144.5354 & $1.000\times$ & 792   & 2,445  & 0.254 \\
Floorplet   & 1 & 0      & $1.000\times$ & 61.4020 & $1.000\times$ & 0   & 0      & --    & 2 & 3,226 & $10.753\times$  & 144.7561 & $1.001\times$ & 37    & 6,858  & 1.879 \\
P2P         & 3 & 6065   & --            & 64.6621 & $1.053\times$ & 285 & 13,119 & 0.100   & 4 & 8,977 & $29.923\times$  & 148.0595 & $1.024\times$ & 324   & 17,407 & 4.634 \\
\midrule
\addlinespace[1pt]
& \multicolumn{8}{c}{\textbf{B8}, $T_0$=333,942} & \multicolumn{8}{c@{}}{\textbf{B16PL}, $T_0$=175,358} \\
\cmidrule(lr){2-9}\cmidrule(l){10-17}
\textbf{Method} & $\bm{\kappa}$ & $\bm{\Delta}$\textbf{T} & $\Delta$TR & Prod. Cost & CR & XN & Pkt & Q/S & $\bm{\kappa}$ & $\bm{\Delta}$\textbf{T} & $\Delta$TR & Prod. Cost & CR & XN & Pkt & Q/S \\
\midrule
\textbf{\SysPartName}   & 2 & 550   & 1               & 69.4080 & 1             & 101 & 2,176  & 0.051 & 3 & \textbf{8,972}  & 1              & \textbf{74.5520} & 1             & 1,272 & 39,395 & 2.221 \\
k-Abl       & 2 & 550   & $1.000\times$   & 69.3502 & $0.999\times$ & 101 & 2,176  & 0.051 & 3 & 11,701 & $1.304\times$  & 73.0141 & $0.979\times$ & 1,230 & 54,585 & 2.379 \\
EI-Abl      & 2 & 550   & $1.000\times$   & 69.4261 & $1.000\times$ & 614 & 2,176  & 0.051 & 3 & 11,595 & $1.292\times$  & 74.0064 & $0.993\times$ & 1,090 & 52,791 & 2.493 \\
MC          & 1 & 0     & $0.000\times$   & 88.4357 & $1.274\times$ & 0   & 0      & --    & 4 & 19,867 & $2.214\times$  & 74.5931 & $1.001\times$ & 1,325 & 86,323 & 2.306 \\
SA          & 2 & 614   & $1.116\times$   & 69.2423 & $0.998\times$ & 101 & 2,282  & 0.059 & 4 & 18,229 & $2.032\times$  & 75.3322 & $1.010\times$ & 1,100 & 86,268 & 3.299 \\
GA          & 2 & 550   & $1.000\times$   & 69.3502 & $0.999\times$ & 101 & 2,176  & 0.051 & 3 & 14,752 & $1.644\times$  & 76.5677 & $1.027\times$ & 1,101 & 66,371 & 1.633 \\
Bin-Abl     & 3 & 7,237 & $13.158\times$  & 71.0348 & $1.023\times$ & 49  & 16,542 & 1.879 & 3 & 20,832 & $2.322\times$  & 74.5127 & $0.999\times$ & 1,078 & 90,711  & 5.452 \\
ChipletPart & 2 & 8,835 & $16.064\times$  & 70.4217 & $1.015\times$ & 276 & 19,577 & 2.472 & 3 & 22,941 & $2.557\times$  & \textbf{72.6705} & $0.975\times$ & 1,046 & 97,430 & 6.469 \\
Floorplet   & 2 & 3,123 & $5.678\times$   & 70.1595 & $1.011\times$ & 37  & 5,206  & 0.625 & 3 & 13,620 & $1.518\times$  & 99.6289 & $1.336\times$ & 273   & 54,367 & 7.687 \\
P2P         & 3 & 2,266 & $4.120\times$   & 71.3093 & $1.027\times$ & 395 & 5,173  & 0.643 & 3 & 20,997 & $2.340\times$  & 74.4453 & $0.999\times$ & 778   & 91,442 & 7.190 \\
\midrule
\addlinespace[1pt]
& \multicolumn{8}{c}{\textbf{B8PL}, $T_0$=337,308} & \multicolumn{8}{c@{}}{\textbf{B32PL}, $T_0$=113,904} \\
\cmidrule(lr){2-9}\cmidrule(l){10-17}
\textbf{Method} & $\bm{\kappa}$ & $\bm{\Delta}$\textbf{T} & $\Delta$TR & Prod. Cost & CR & XN & Pkt & Q/S & $\bm{\kappa}$ & $\bm{\Delta}$\textbf{T} & $\Delta$TR & Prod. Cost & CR & XN & Pkt & Q/S \\
\midrule
\textbf{\SysPartName}   & 1 & 0     & 1             & 66.3157 & 1             & 0   & 0      & --    & 7  & \textbf{31,642} & 1              & \textbf{93.7409}  & 1             & 3,411 & 300,171 & 7.465 \\
k-Abl       & 1 & 0     & $1.000\times$ & 66.3194 & $1.000\times$ & 0   & 0      & --    & 7  & 37,814 & $1.195\times$  & 94.7701  & $1.011\times$ & 2,961 & 352,161 & 8.153 \\
EI-Abl      & 1 & 0     & $1.000\times$ & 66.3097 & $1.000\times$ & 0   & 0      & --    & 8  & 38,018 & $1.202\times$  & 94.5436  & $1.009\times$ & 3,137 & 358,901 & 6.297 \\
MC          & 1 & 0     & $1.000\times$ & 66.3012 & $1.000\times$ & 0   & 0      & --    & 8  & 38,837 & $1.227\times$  & 103.4731 & $1.104\times$ & 3,244 & 381,728 & 5.377 \\
SA          & 1 & 0     & $1.000\times$ & 66.3059 & $1.000\times$ & 0   & 0      & --    & 12 & 41,875 & $1.323\times$  & 101.5081 & $1.083\times$ & 3,308 & 414,079 & 5.410 \\
GA          & 1 & 0     & $1.000\times$ & 66.3072 & $1.000\times$ & 0   & 0      & --    & 11 & 39,774 & $1.257\times$  & 98.6920  & $1.053\times$ & 3,393 & 396,578 & 4.628 \\
Bin-Abl     & 2 & 6,204 & --            & 65.3355 & $0.985\times$ & 49  & 20,329 & 1.533 & 3  & 39,203 & $1.239\times$  & 136.8115 & $1.459\times$ & 456   & 146,723 & 58.262 \\
ChipletPart & 2 & 7,517 & --            & 65.1881 & $0.983\times$ & 275 & 21,437 & 2.941 & 3  & 43,847 & $1.386\times$  & 136.4839 & $1.456\times$ & 1,521 & 263,029 & 29.697 \\
Floorplet   & 1 & 0     & $1.000\times$ & 66.3106 & $1.000\times$ & 0   & 0      & --    & 8  & 40,996 & $1.296\times$  & 94.5185  & $1.008\times$ & 3,048 & 417,500 & 9.492 \\
P2P         & 4 & 5,092 & --            & 68.8645 & $1.038\times$ & 469 & 17,564 & 0.673 & 2  & 40,107 & $1.268\times$  & 147.0403 & $1.569\times$ & 999   & 162,615 & 29.733 \\
\bottomrule
\end{tabular*}
\par\vspace{3pt}
\begin{minipage}{\textwidth}
    \scriptsize
    \textit{Abbreviations:}
    $\Delta$T = cycle increase over the unpartitioned baseline;
    $\Delta$TR = cycle-increase rate normalized to \SysPartName;
    Prod. Cost = estimated production cost;
    CR = production cost normalized to \SysPartName;
    XN = cross-chiplet nets;
    Pkt = inter-chiplet packets;
    Q/S = ratio of link queueing ticks to serialization ticks.
\end{minipage}
\end{table*}

%% file: docs/7_conclusion.tex
\section{Conclusion}\label{article:conclusion}

We presented \SysPartName, a closed-loop framework that jointly optimizes chiplet count and module assignment. Bridging RTL and architectural models enables candidate evaluation via co-placement and system simulation, while co-assignment-based Bayesian optimization makes variable-count search tractable. On four multi-chiplet benchmarks, \SysPartName reduces geometric-mean D2D cycle overhead by 65.5--77.1\% and system cost by 7.5--11.7\% over prior frameworks, showing the value of incorporating physical geometry and workload communication directly into SoC disaggregation decisions.

%% file: docs/8_acknowledge.tex
\section*{Content Generated by AI}
During the preparation of this manuscript, AI tools were used solely for language polishing and grammatical refinement. 
The authors reviewed and verified the final manuscript and take full responsibility for its content.